\documentclass[twocolumn]{aastex701}

\newcommand{\nii}{[N\,{\sc ii}]}
\newcommand{\sii}{[S\,{\sc ii}]}
\newcommand{\oi}{[O\,{\sc i}]}
\newcommand{\hii}{H\,{\sc ii}}

\makeatletter
\def\dataset{\def\doi##1{https://doi.org/##1}%
\@ifnextchar[{\ydataset}{\xdataset}}
\makeatother

\begin{document}

\title{Two new bright planetary nebulae in M33 from deep learning on \textit{HST} images}

\shorttitle{Two new bright PNe in M33}
\shortauthors{Atilgan et al.}

\correspondingauthor{Naz{\i}m Aksaker}

\author[0009-0001-4184-9786]{Yigit C. Atilgan}
\affiliation{Space Science and Solar Energy Research and Application Center (UZAYMER), Çukurova University, 01330, Adana, Türkiye}
\email{itsycanatilgan@gmail.com}

\author[0000-0002-4450-5735]{Ammar Abbas Elmas}
\affiliation{Department of Computer Engineering, Faculty of Engineering, Çukurova University, Adana, Türkiye}
\email{aelmas@cu.edu.tr}

\author[0000-0001-8721-5036]{Naz{\i}m Aksaker}
\affiliation{Space Science and Solar Energy Research and Application Center (UZAYMER), Çukurova University, 01330, Adana, Türkiye}
\affiliation{Adana Organised Industrial Zones Vocational School of Technical Science, \c{C}ukurova University, Adana 01410, T\"urkiye}
\email[show]{naksaker@cu.edu.tr}

\author[0000-0001-9533-9805]{Aysun Akyuz}
\affiliation{Space Science and Solar Energy Research and Application Center (UZAYMER), Çukurova University, 01330, Adana, Türkiye}
\affiliation{Department of Physics, Çukurova University, Adana 01330, Türkiye}
\email{aakyuz@cu.edu.tr}

\author[0000-0001-7323-6864]{Mehmet Sarıgül}
\affiliation{Department of Computer Engineering, Faculty of Engineering, Çukurova University, Adana, Türkiye}
\email{msarigul@cu.edu.tr}

\author[0000-0001-5197-2457]{Alexander Vinokurov}
\affiliation{Special Astrophysical Observatory of the Russian Academy of Sciences, Nizhny Arkhyz 369167, Russia}
\email{}

\author[0000-0002-8601-8417]{Yulia Solovyeva}
\affiliation{Special Astrophysical Observatory of the Russian Academy of Sciences, Nizhny Arkhyz 369167, Russia}
\email{}

\begin{abstract}
Deep-learning detectors can find planetary nebulae (PNe) in broad-band \textit{Hubble Space
Telescope} images, but most galaxies have too few known PNe to train one. We test whether a
detector trained on M31 can search M33 without any new labels. Applied to the optical bands of the
Panchromatic Hubble Andromeda Treasury: Triangulum Extended Region (PHATTER), it places 19 cataloged PNe and 5 possible PNe among its top 50 candidates. We
check the candidates with ground-based [O\,{\sc iii}] and H$\alpha$ imaging from two epochs and
with archival integral-field spectra, and we name nine emission-line sources that no catalog
classifies with a spectrum. Two of them are compact, have the colors of PNe and the [O\,{\sc iii}]/H$\alpha$ ratios
of known PNe, and with $m_{5007}$ of 21.25 and 20.63\,mag they are among the brightest PNe of M33. We
took long-slit spectra of both, with the 1.5-m RTT150 and the 6-m BTA telescopes. Both show the
[O\,{\sc iii}] doublet at the velocity of M33 and an [O\,{\sc iii}]/H$\beta$ ratio above 11, which
confirms them as PNe. The brighter one is as bright as the brightest PN known in the galaxy. Both lie well above the limit of the main PN survey of M33, which suggests that bright PNe
can be removed as H\,{\sc ii} regions by tests that reject sources with strong continuum. The
integral-field spectra also reveal a new supernova remnant candidate. A detector trained in one
galaxy can therefore find bright PNe that ground-based surveys of another galaxy have missed.
\end{abstract}


\section{Introduction}
\label{sec:intro}

Planetary nebulae (PNe) are the ionized shells ejected by stars of about 0.8--8\,$M_\odot$ near the
end of their evolution, and they remain visible for a few $10^4$\,yr \citep{2022PASP..134b2001K}.
The optical spectra of PNe are dominated by strong emission lines, above all
[O\,{\sc iii}]\,$\lambda5007$. This line allows single PNe to be detected in other galaxies, where
the bright-end cutoff of the planetary nebula luminosity function (PNLF) serves as a distance
indicator \citep{1989ApJ...339...53C}.

PNe also provide important insights into the stellar populations and evolution of galaxies, particularly in nearby systems such as M33, where individual PNe can be identified and studied. M33, the Triangulum galaxy, is the third spiral of the Local Group and, after M31, the nearest one
whose PNe can be studied one by one across a whole disk. Its PNe have been used
to measure its distance through the PNLF and to trace the kinematics of its disk
\citep{2004ApJ...614..167C}, and to measure the chemical abundances of
its old and intermediate-age populations \citep{2009ApJ...696..729M}. All of these studies depend
on a catalog of PNe that is complete and free of other emission-line sources. The catalogs of M33
come from narrow-band [O\,{\sc iii}] imaging from the ground. \citet{2000A&A...355..713M} and
\citet{2001A&A...367..498M} identified a large sample of candidates, and \citet{2004ApJ...614..167C}
listed 152 PNe from [O\,{\sc iii}] and H$\alpha$ images, which are still the basis of the PN
entries in SIMBAD. Later surveys extended the search to the outer disk
\citep{2018A&A...612A..35G}, added candidates from spectra \citep{2022ApJ...925...76A} and
classified PNe in integral-field data \citep{2025A&A...697A.148B}. From the ground, however, a
compact \hii\ region and a PN look alike, and both are classified mainly by their compactness and
by the strength of [O\,{\sc iii}] relative to H$\alpha$.

Deep-learning detectors have been used to search for Galactic PNe in H$\alpha$ surveys
\citep{2024MNRAS.528.4733S,2026AJ....172..238S}, and neural networks separate extragalactic PNe from
\hii\ regions and supernova remnants in integral-field spectra
\citep{2025A&A...694A.212B,2025A&A...697A.148B}. In \citet[hereafter Paper~I]{2026arXiv261024554A}
we showed that extragalactic PNe can also be found in broad-band \textit{Hubble Space Telescope}
(\textit{HST}) images alone. Such images exist for many more galaxies than narrow-band surveys. At
the resolution of \textit{HST}, many compact \hii\ regions are resolved while PNe remain
unresolved, which makes the two easier to separate than in ground-based images. In M31 we trained Faster R-CNN
detectors \citep{2015arXiv150601497R} with partial supervision, so that PNe missing from the
catalogs were not taught as background, and combined four of them into an ensemble whose list
places 73\% of the known PNe of held-out fields in its top 200. The search then gave one new source
that meets the PN criteria of the main M31 surveys. The Panchromatic Hubble Andromeda Treasury: Triangulum Extended Region (PHATTER)
\citep{2021ApJS..253...53W}
imaged the inner disk of M33 in the same filters and with the same instruments, so it offers a
natural test of whether a detector trained in one galaxy can be used in another without new
labels. This matters in practice, because M33 has only a few dozen cataloged PNe in the PHATTER
area, far too few to train a detector of its own.

A transfer between galaxies, however, is not guaranteed to work. M33 is less massive than M31,
forms stars at a higher rate per unit area and has a younger disk, so the same filters record a
different mix of stars. A detector meets this difference as a change in its inputs, and detectors
are known to lose accuracy when the data they are applied to differ from those they were trained on.
In this paper we therefore first measure how the inputs of M33 differ from those of M31 and adapt
the ensemble to the difference, without retraining and without labels from M33. We then survey M33, check the candidates for cosmic rays and against
independent narrow-band data, and follow the sources with an [O\,{\sc iii}] excess through a chain
of tests that separates PNe from \hii\ regions, emission-line stars and supernova remnants (SNRs).
The paper is organized as follows. Section~\ref{sec:data} describes the data, Section~\ref{sec:adapt} the adaptation of the detector,
Section~\ref{sec:survey} the survey and its checks, and Section~\ref{sec:cands} the candidates,
together with spectra of two of them.
Section~\ref{sec:disc} discusses why the two new PNe were missed and what the transfer
teaches.

\section{Data}
\label{sec:data}

\subsection{HST mosaics}
\label{sec:hst}

\begin{figure*}
    \centering
    \includegraphics[width=\textwidth]{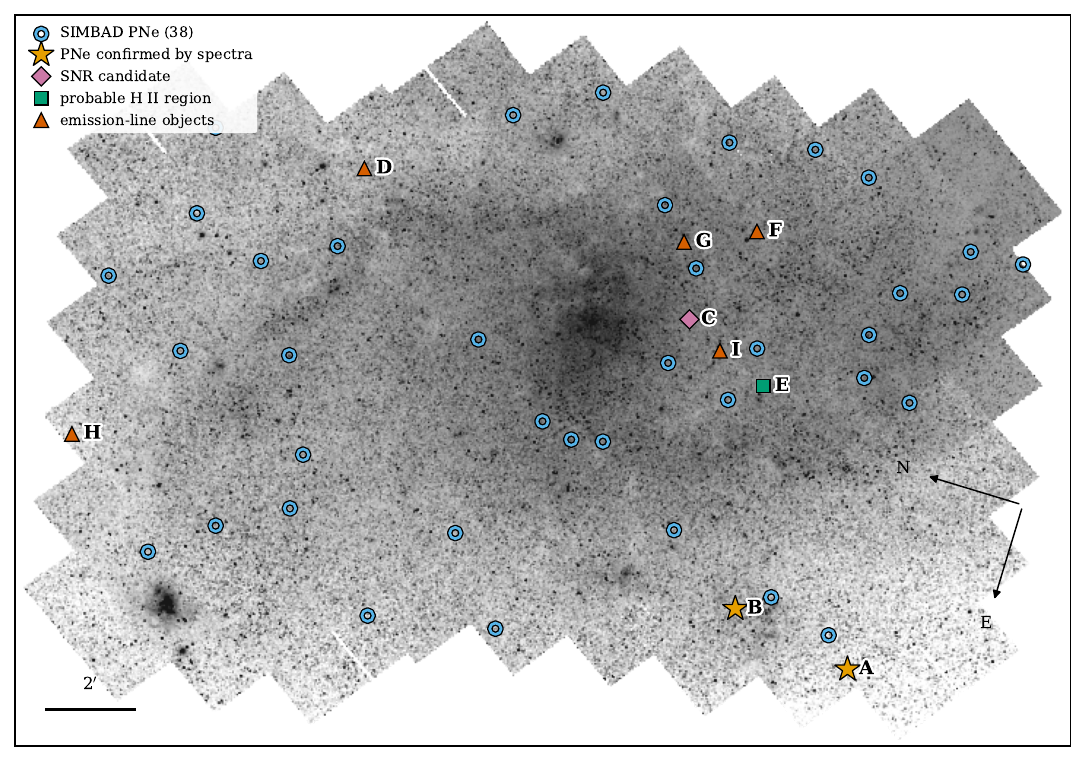}
    \caption{The PHATTER F475W mosaic of M33, rotated so that the long axis of the mosaic runs
    horizontally. The arrows mark north and east. Open circles mark the 38 SIMBAD PNe inside the
    mosaic. The sources named in this paper (Table~\ref{tab:cands}) are labeled with their letters.
    Stars mark the two PNe confirmed by spectra (M33A and M33B), the diamond the SNR candidate (M33C),
    the square the probable \hii\ region (M33E) and triangles the emission-line objects. The bar is
    $2\arcmin$ long.}
    \label{fig:footprint}
\end{figure*}

We use the PHATTER mosaics of M33 \citep{2021ApJS..253...53W} from MAST, and we adopt a distance
of 840\,kpc \citep{1991ApJ...372..455F}, at which $1\arcsec$ corresponds to 4.07\,pc. As in Paper~I,
the detectors see the ACS/WFC bands F475W and F814W, in which a PN is very blue because F475W
contains the [O\,{\sc iii}] and H$\beta$ lines while F814W records mostly continuum. We resampled
these mosaics from $0\farcs035$ to the $0\farcs05$ pixels of the M31 mosaics with flux
conservation, so that a PN covers the same number of pixels in both galaxies. The WFC3/UVIS bands
F336W and F275W ($0\farcs04$ per pixel) were mapped onto the same grid by nearest pixel during the
survey, as in M31. Unlike the single-visit products we had to align in M31, the PHATTER UV mosaics
are already registered to the optical bands. Measured on about 5000 stars per band, their offset is
below $0\farcs001$, so we applied no shift. The UV bands cover 79\% of the survey windows with data
(Table~\ref{tab:data}). Figure~\ref{fig:footprint} shows the mosaic together with the cataloged PNe
and the sources we name in Section~\ref{sec:cands}.

The PHATTER mosaics differ from those of M31 in one more way that matters for a search. Each band
of a PHATTER brick was combined from all overlapping exposures with outlier rejection
\citep{2021ApJS..253...53W}, while the PHAST half of the M31 mosaics has only two exposures per
filter. Cosmic-ray residuals, which were the main artifact among the M31 candidates, should
therefore be rare in M33, and we test this in Section~\ref{sec:cosmic}.

\begin{table}
    \centering
    \caption{Summary of the data used in M33.}
    \label{tab:data}
    \begin{tabular}{ll}
        \hline
        \parbox[t]{2.4cm}{\strut Item\strut} & \parbox[t]{5.2cm}{\strut Value\strut} \\
        \hline
        \parbox[t]{2.4cm}{\strut Mosaics\strut} & \parbox[t]{5.2cm}{\strut PHATTER HLSP, ACS/WFC F475W and F814W, WFC3/UVIS F336W and F275W\strut} \\
        \parbox[t]{2.4cm}{\strut Pixel scale\strut} & \parbox[t]{5.2cm}{\strut optical resampled to $0\farcs05$, UV mapped to the same grid\strut} \\
        \parbox[t]{2.4cm}{\strut UV coverage\strut} & \parbox[t]{5.2cm}{\strut 79\% of the survey windows with data\strut} \\
        \parbox[t]{2.4cm}{\strut Cataloged PNe\strut} & \parbox[t]{5.2cm}{\strut 38 SIMBAD PNe and 66 possible PNe on the mosaics\strut} \\
        \parbox[t]{2.4cm}{\strut {[O\,{\sc iii}]} epoch 1\strut} & \parbox[t]{5.2cm}{\strut CFHT MegaCam [O\,{\sc iii}] and $g$, program 20BC08 (2020)\strut} \\
        \parbox[t]{2.4cm}{\strut {[O\,{\sc iii}]} epoch 2, H$\alpha$\strut} & \parbox[t]{5.2cm}{\strut KPNO Mosaic, NOIRLab programs 2011B-0289 and 2014B-0178\strut} \\
        \parbox[t]{2.4cm}{\strut Spectra\strut} & \parbox[t]{5.2cm}{\strut VLT/MUSE cubes from the ESO archive, where available, and long-slit spectra of M33B (RTT150/TFOSC) and M33A (BTA/SCORPIO-2) (Sections~\ref{sec:spec} and \ref{sec:specA})\strut} \\
        \hline
    \end{tabular}
\end{table}

\subsection{Known objects}
\label{sec:labels}

No M33 object was used to train the detectors, so in M33 the catalogs serve only to score the
lists. On the area with data, SIMBAD lists 38 PNe, all from \citet{2004ApJ...614..167C}, and 66
possible PNe, together with about 400 \hii\ regions and several thousand stars and clusters.
\citet{2004ApJ...614..167C} themselves list 61 PNe on this area, and SIMBAD gives the other 23 as
possible PNe, under another type or at offset positions.
We match a candidate to a cataloged object within 15 pixels ($0\farcs75$), as in Paper~I. Since the
catalog positions come from ground-based images, this tolerance misses some objects, and we
therefore also searched all VizieR catalogs \citep{2000A&AS..143...23O} and NED within $3\arcsec$ of
every candidate that we followed up (Section~\ref{sec:chain}).

\subsection{Narrow-band data}
\label{sec:nbdata}

The main independent check comes from CFHT MegaCam \citep{2003SPIE.4841...72B} imaging of M33 in
[O\,{\sc iii}] and $g$, taken in 2020 for a PN survey (program 20BC08), whose results we could not
find in print. The program has 30 [O\,{\sc iii}] exposures with a total of 8\,ks, and as in Paper~I
we cut $20\arcsec$ around each candidate from every single exposure processed with Elixir
\citep{2004PASP..116..449M}. Because the Elixir zero points of this program do not give the
[O\,{\sc iii}] magnitude directly, we calibrated the [O\,{\sc iii}] flux on the PNe of
\citet{2004ApJ...614..167C}, using the 61 of them that lie on the \textit{HST} mosaics. Measured on
the 47 with a signal-to-noise ratio (S/N) above 10, the zero point has a scatter of 0.10\,mag. For
the 57 with an S/N above 5, our $m_{5007}$ scatters by 0.12\,mag around theirs, which we take as the
error of a single $m_{5007}$. All 60 of these PNe brighter than $m_{5007} = 24.5$ are recovered, and
the only fainter one is not. The measurement scales the exposures to each
other and removes the continuum using 400 random sky positions $3\arcsec$ to $14\arcsec$ from each
source. For some sources the continuum term depends on which positions are drawn, so for the
named sources we instead use a fixed grid of positions that fills the same ring. For most of them
the results do not change when the grid step changes, and compared with the random positions their
$m_{5007}$ changes by at most 0.07\,mag and their MegaCam S/N by less than 15\%, so we keep the
earlier values. The $m_{5007}$ of M33I changes by about 0.2\,mag, and we give the grid value. M33H
lies near a detector edge in most MegaCam exposures, and only 6 of its 20 [O\,{\sc iii}] and at
most 4 of its 16 $g$ exposures cover at least half of the ring of sky positions. Its continuum term
is therefore poorly determined, and its $m_{5007}$ changes by up to 2\,mag between positions and
grid steps, so we give only a range, and its MegaCam S/N is uncertain as well (Table~\ref{tab:cands}).

A single epoch can be fooled by a moving object or a defect, and [O\,{\sc iii}] alone does not tell
a PN from an \hii\ region. We therefore also use archival Mosaic imaging from Kitt Peak National Observatory (KPNO) in the
NOIRLab archive, which provides a second [O\,{\sc iii}] epoch nine
years earlier (program 2011B-0289) and H$\alpha$ with adjacent continuum bands (programs 2011B-0289
and 2014B-0178). We downloaded only the CCDs that contain the targets and calibrated each exposure
with its own zero point, and we measured them in the same way as the MegaCam images, with the
fixed grid for the named sources. For these sources the S/N of the 2011 [O\,{\sc iii}] and of
H$\alpha$ divides the excess in the $1\farcs5$ aperture by the scatter of the same measurement over
the grid. This scatter includes the diffuse emission of M33 and does not decrease when exposures are
combined, so this S/N is lower than one from pixel noise. A typical target lies in 19 H$\alpha$
exposures, so a source has to appear in many separate frames, and we report how many of them show
it. Because the same diffuse emission enters every exposure, these counts are not independent tests. The H$\alpha$ and [O\,{\sc
iii}] images of the Local Group Galaxy Survey (LGGS) \citep{2006AJ....131.2478M} give a third,
uncalibrated epoch. Where a target lies in an integral-field cube of MUSE \citep{2010SPIE.7735E..08B}
in the ESO archive, we cut a $4\arcsec$ subcube around it, which gives the \nii\ and \sii\ lines
that the images lack.

\section{Adapting the detector to M33}
\label{sec:adapt}

\subsection{The detector of Paper I}
\label{sec:paper1}

The detectors are described in Paper~I, and we summarize only what the transfer depends on. Each is
a Faster R-CNN with either a ResNet-50 \citep{2016cvpr.confE...1H} or a tiny Swin Transformer
(Swin-T) backbone \citep{2021arXiv210314030L}. The ResNet-50 models see three channels, [F814W,
mean of F814W and F475W, F475W], while the Swin-T models of the delivered ensemble see four,
[F814W, F475W, F336W, F275W]. Every input is scaled before it enters the network. The percentile
stretch, used by three of the four members, maps the 1--99 percentile range of each $128$ or $64$
pixel crop, shared by its channels, onto the input range. The fourth member uses an asinh stretch
with fixed scales. The members were trained on the PNe of M31 (432 in the training part, 635 after retraining on all
labels) and chosen on a validation part of the M31 mosaics, and their ranks are summed into one list. In the delivered ensemble of Paper~I, which
we call the M31 ensemble here, one ResNet-50 member covers the area without UV data, and the three
Swin-T members use the UV bands.

\subsection{A brighter input distribution}
\label{sec:shift}

In a first survey with the M31 ensemble, its UV members returned only about half as many detections per
window in M33 as in M31, and we therefore compared the inputs of the two galaxies. In 120 random survey
windows with UV data from each galaxy, the pixel noise is the same, but the bright end is not. The
99.5th percentile of the raw pixel values is 8.2 times higher in M33 in F275W, 5.9 times in F336W,
2.0 times in F475W and 1.25 times in F814W. In more than half of the M33 windows, the UV tail is
brighter than in 99\% of the M31 windows.

A difference in units or zero points could produce the same effect, so we checked both. The ratio
of UV to F475W flux of single stars agrees between the two galaxies to 0.08\,dex at the blue end,
and the photometric zero points of our mosaics, measured against the PHAT
\citep{2014ApJS..215....9W} and PHATTER \citep{2021ApJS..253...53W} DOLPHOT catalogs in 10 windows
of each galaxy, differ by only $+0.07$\,mag in F475W and $+0.21$\,mag in F814W. These differences are
small and of the wrong sign to explain a brighter M33. The shift is therefore physical, and the
simplest reading, which we did not test further, is that a window of M33 contains more young,
UV-bright stars than a window of M31. Rescaling the M33 inputs to match M31 would therefore not
correct an artifact, and whether it would help the detectors we have not tested.

\begin{figure}
    \centering
    \includegraphics[width=\columnwidth]{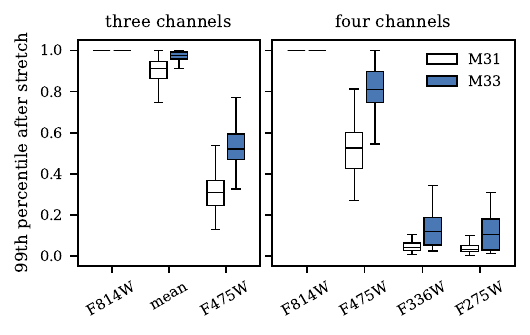}
    \caption{The inputs of the detector in M31 (open) and M33 (filled). Each box shows the 99th
    percentile of a channel after the percentile stretch, in 150 survey windows with UV data per
    galaxy. Left, the three-channel input of the ResNet-50 members, right, the four-channel input of
    the Swin-T members of the M31 ensemble. The UV channels shift most.}
    \label{fig:shift}
\end{figure}

The shift reaches the networks through the stretch. Because the percentile stretch is shared by the
channels of a crop, its upper limit is set mostly by F814W, and the other channels follow it.
In a second, independent sample of 150 survey windows with UV data per galaxy, the 99th percentile
of the stretched F475W channel rises from 0.53 in M31 to 0.81 in M33 for
the four-channel input, and from 0.31 to 0.52 for the three-channel input. The UV channels move
further, from 0.04 and 0.03 to 0.12 and 0.10, or three times their M31 values
(Figure~\ref{fig:shift}). All members therefore see a brighter F475W channel than in training, while
the Swin-T members of the M31 ensemble see, in addition, UV channels three times brighter. Taking the
stretch limits from the optical channels alone would remove part of this shift, but it would change
the inputs of M31 as well (by a median of 0.18 per channel), so it cannot be used without
retraining.

\subsection{An ensemble without UV}
\label{sec:u4}

Since the UV channels shift most, we survey M33 with an ensemble whose members do not see them. It
is chosen with the same rule as in Paper~I, applied to the M31 validation part and to models that
had already been trained for Paper~I, so no M33 data entered the choice. The pool consists of the
three-channel ResNet-50 models of the final M31 experiment and the three-channel Swin-T models of
its backbone comparison. As in Paper~I, the most frequent combination of members combines two
backbones and two crop sizes, here a ResNet-50 and a Swin-T model with the percentile stretch and
crops of 64 and 128 pixels each. The two ResNet-50 members are the versions retrained on all M31
labels, while the two Swin-T members were trained on the M31 training part only, because only these
exist without UV input. The weights of all four members are public \citep{pndetector_zenodo}. In the selection, which scores each choice on random halves of the M31
validation part with a random seed of each member and uses the versions trained on the training part
only, it reaches a mean P@50 of 0.75 and P@200 of
0.259, the fractions of known PNe among the 50 and 200 highest-ranked objects (Paper~I). The rule
that gave the M31 ensemble reaches 0.76 and 0.266 in the same procedure.

The cost of this choice is small. The ensemble still sees a brighter F475W channel than in M31, but
this shift is the same for all members, about 1.7 times in the stretched input, and much smaller than
the threefold shift of the UV channels. It also gives up what UV added in M31, where the UV bands
halved the hot stars among the unlabeled candidates (Paper~I), so in M33 we separate hot stars with
the \textit{HST} colors of each followed-up source instead (Section~\ref{sec:chain}). In return, the
ensemble works on all of the mosaics and not only where UV data exist.

\section{The survey of M33}
\label{sec:survey}

\subsection{Survey and recovery of known PNe}
\label{sec:recovery}

We surveyed the mosaics with windows of $512 \times 512$ pixels and the same ownership rule as in
Paper~I, by which each detection is kept only by the window whose center it is closest to. Of 4484
windows, 3042 contain data, and the four members together give a list of 1015 distinct candidates.

\begin{table}
    \centering
    \caption{Cataloged objects among the top $L$ candidates in M33. Columns give SIMBAD PNe,
    possible PNe, objects of other types and uncataloged sources. The area with data holds 38 PNe
    and 66 possible PNe.}
    \label{tab:recovery}
    \begin{tabular}{rcccc}
        \hline
        $L$ & PN & Possible PN & Other type & Uncataloged \\
        \hline
        50   & 19 & 5  & 3  & 23 \\
        200  & 22 & 5  & 10 & 163 \\
        400  & 26 & 7  & 18 & 349 \\
        1000 & 27 & 10 & 41 & 922 \\
        \hline
    \end{tabular}
\end{table}

The cataloged PNe sit at the top of the list (Table~\ref{tab:recovery}). The top 50 holds 19 PNe
and 5 possible PNe, and 19 of the 27 PNe that the list contains within its first 1000 candidates are
already among these 50. Counted against all 61 PNe of \citet{2004ApJ...614..167C} on the mosaics, 39 are among our
first 1000 candidates, and recovery depends on brightness: 34 of the 40 PNe with $m_{5007} < 23$
are found, 5 of the 16 between 23 and 24, and none of the 5 fainter ones. Of the 22 that are missed,
11 are detected by at least one member, with scores of 0.57 to 0.99, but rank below the first 1000
candidates, since in M33 the ResNet-50 members also give high scores to about $10^4$ other sources.
Two more are detected only when the PN lies at the center of the window. The remaining nine are not
detected even then. Seven of them are fainter than $m_{5007} = 23$, and on \textit{HST} most lie in
crowded fields of blue stars where no distinct point source stands out.
The cataloged objects of other types are few. Among the first 1000 they are mostly
single stars, eclipsing binaries, Wolf--Rayet stars and Mira variables, together with three \hii\
regions, and the first 400 contain no red supergiant candidate.

\subsection{Cosmic rays}
\label{sec:cosmic}

In M31, cosmic-ray residuals in areas covered by one exposure were a main contaminant, and we
removed them by checking each candidate in the individual exposures (Paper~I). In M33 we applied
the same check, with the same thresholds and with the UV exposures added. In the first survey with
the M31 ensemble (Section~\ref{sec:shift}), all of its top 400 candidates were checked, and none of
them is a cosmic ray. Of these, 360 are confirmed as real in at least one band, which sets a 95\%
upper limit of 0.83\% on cosmic rays, and 40 remain undecided because too few exposures cover them.
The top 400 candidates of our list were checked in the same way, and none of them is a cosmic ray
either. Of these, 379 are confirmed as real, 9 of them only in another band, which sets a 95\% upper
limit of 0.79\%, and 21 remain undecided, mostly because too few exposures cover them. Of the
candidates ranked 401 to 1000, 206 had already been checked in earlier surveys of M33, and none of
them is a cosmic ray. The remaining 394 could not be checked, because the MAST service that lists
the exposures failed during that run. Since no cosmic ray was found among the 606 checked
candidates, we expect few among the others, as the outlier rejection of the PHATTER mosaics suggests
(Section~\ref{sec:hst}), although this has not been verified source by source.

\subsection{[O III] in the candidates}
\label{sec:oiii}

For every candidate we measured the [O\,{\sc iii}] excess over the continuum in the MegaCam images
in apertures of radius $0\farcs8$ and $1\farcs5$, with the continuum taken from the $g$ images
scaled on field stars, and called a candidate detected when the excess has an S/N above 5 in either
aperture. The check works on known objects, since all PNe and possible PNe in the top 400 of the
first survey are detected. At random positions in the same cutouts, 1.3--1.5\% of the apertures
pass the same threshold, so about 14 of 1000 candidates may show an excess by chance. Some candidates also pass because the scaled $g$ image does not fully
remove the continuum of a red star, so we measured this color term on 255 stars with LGGS colors. It
changes the excess by at most 2\% of the $g$ flux across $-0.3 < B-V < 1.0$, and an excess is
attributed to emission only when it lies well beyond this term.

We followed up the first 1000 candidates of our list. This depth is a choice set by the cost of the
checks, separate from the list lengths used to score models in Paper~I, and the cataloged PNe
hardly increase beyond rank 400 (Table~\ref{tab:recovery}). Among these 1000 candidates, 76 show an excess, namely 27 PNe, 10 possible PNe, 3 \hii\
regions, 5 objects of other types and 31 uncataloged sources. Because the first survey with the M31
ensemble had already been checked in the same way, we add the 27 uncataloged sources with an excess
that only its top 400 contains. This gives 58 uncataloged sources with an [O\,{\sc iii}] excess,
which we followed up as described next.

\section{The candidates}
\label{sec:cands}

\subsection{From an excess to a candidate}
\label{sec:chain}

An [O\,{\sc iii}] excess alone does not make a PN, and the 58 sources were therefore tested in a
fixed order, each step removing a known kind of impostor. We first searched the literature, which
showed that 15 of them are known objects that the $0\farcs75$ match to SIMBAD had missed. Four are
PNe of \citet{2004ApJ...614..167C}, and 11 are \hii\ regions, emission regions or emission-line stars,
at least four of them with spectra. One of the four PNe was found $1\farcs25$ from the candidate, on
which the detector had placed its box on a neighboring pair of stars, and it was recovered only by
the position test below.

Next, we located the emission itself. The continuum-subtracted [O\,{\sc iii}] images were stacked,
and the centroid of the excess was tied to the \textit{HST} frame through isolated bright stars
that appear in both. On the two strongest sources of Section~\ref{sec:new}, this places the emission
within $0\farcs17$ and $0\farcs12$ of the \textit{HST} source. In 21 sources, however, the excess
turned out to be a positive and negative pattern around a star, the residual of subtracting two
images with different point-spread functions, and these were set aside. In several others the
emission lies $0\farcs4$ to $1\farcs6$ from the candidate, on a fainter source or in diffuse gas,
and we use the position of the emission from then on.

For the sources that remained, we measured the \textit{HST} counterpart. We fitted the F475W
profile and compared its width with that of nearby stars, and we matched the source to the nearest
PHATTER DOLPHOT source \citep{2021ApJS..253...53W}, checking that our own aperture magnitude agrees.
The nearest match matters, because the brightest source within $0\farcs3$ can be a different star.
For reference, the 30 cataloged PNe and possible PNe in our lists that have a DOLPHOT match have a
median F475W$-$F814W of $-1.17$ (10th to 90th percentile $-1.46$ to $-0.77$), 97\% of them lie in
the color--magnitude box of \citet{2014ApJ...792..121V}, and their median F336W$-$F475W is $+0.51$,
because the [O\,{\sc iii}] line brightens F475W. A hot star is blue in both colors, with
F336W$-$F475W below about $-1$, so the two colors together separate a PN from a hot star even where
the color--magnitude box does not. The median width of these PNe relative to stars is 1.09 (5th to
95th percentile 1.03 to 1.59).

\begin{figure}
    \centering
    \includegraphics[width=\columnwidth]{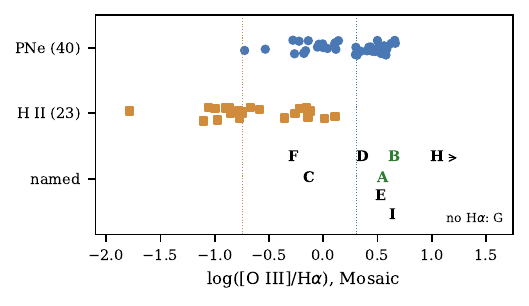}
    \caption{The ratio of [O\,{\sc iii}] to H$\alpha$ in the Mosaic images for PNe of
    \citet{2004ApJ...614..167C} (circles) and cataloged \hii\ regions (squares), both only where H$\alpha$ is detected with
    S/N above 5, and for the named sources
    (letters, Table~\ref{tab:cands}). Dotted lines mark the medians of the two reference groups. An
    arrow marks a lower limit where the H$\alpha$ S/N is below 2, and sources with negative H$\alpha$
    are listed at the bottom. The ratio is on the same uncalibrated scale for all objects.}
    \label{fig:ratio}
\end{figure}

Finally, we used H$\alpha$ and the second [O\,{\sc iii}] epoch. On 61 PNe of
\citet{2004ApJ...614..167C} in the PHATTER area, H$\alpha$ is detected with S/N above 5 in 40 and the 2011 [O\,{\sc iii}]
in 46. For the 40 PNe detected in H$\alpha$, the median $\log($[O\,{\sc iii}]/H$\alpha)$
in the Mosaic images is $+0.31$ (10th to 90th percentile $-0.23$ to $+0.58$, full range $-0.72$
to $+0.66$). The H$\alpha$
filter also passes \nii, so this ratio, as in \citet{2004ApJ...614..167C}, is [O\,{\sc iii}]/(H$\alpha$+\nii). Of 60 cataloged \hii\
regions, 23 are detected in H$\alpha$ with S/N above 5, and they lie between $-1.78$ and
$+0.11$, with a median of $-0.74$. The ratio separates the two classes clearly, though
not completely, since faint PNe reach the values of \hii\ regions (Figure~\ref{fig:ratio}). Ten sources were not seen in the
second epoch, and two more were confirmed neither by the second epoch nor by H$\alpha$.

One more source passes these tests, but its emission lies $1\farcs45$ (5.9\,pc) from the hot, bright
star that the detector ranked, on a separate faint and resolved knot. The detector did not select
this emission, so we do not count it as a result of the search. Nine sources survive the chain, in
the sense that their emission is confirmed by a second epoch, by H$\alpha$ or by a spectrum and that
no catalog classifies it with a spectrum (Table~\ref{tab:chain}). Not all of them are PNe. Following Paper~I, we
designate them UZAYMER M33A to M33I, and we give each the class that our tests support, from PN to
emission-line object of unknown nature (Table~\ref{tab:cands}).

\begin{table}
    \centering
    \caption{Outcome for the 58 uncataloged sources with an [O\,{\sc iii}] excess.}
    \label{tab:chain}
    \begin{tabular}{lr}
        \hline
        \parbox[t]{5.6cm}{\strut Outcome\strut} & Sources \\
        \hline
        \parbox[t]{5.6cm}{\strut Known PN missed by the SIMBAD match\strut} & 4 \\
        \parbox[t]{5.6cm}{\strut Known \hii\ region, emission region or emission-line star\strut} & 11 \\
        \parbox[t]{5.6cm}{\strut Continuum residual around a star\strut} & 21 \\
        \parbox[t]{5.6cm}{\strut Not confirmed by a second epoch or H$\alpha$\strut} & 12 \\
        \parbox[t]{5.6cm}{\strut Emission on a separate source, $1\farcs45$ from the candidate\strut} & 1 \\
        \parbox[t]{5.6cm}{\strut Named in Table~\ref{tab:cands}\strut} & 9 \\
        \hline
    \end{tabular}
\end{table}

\begin{table*}
    \centering
    \caption{The named sources. The columns follow the tests of Section~\ref{sec:chain}. The MegaCam
    [O\,{\sc iii}] images of 2020 detect the source, and its S/N is given in apertures of radius
    $1\farcs5$ and $0\farcs8$ (Section~\ref{sec:oiii}). The KPNO Mosaic images confirm it, with
    [O\,{\sc iii}] from 2011, nine years earlier, and H$\alpha$ from 2011 and 2014. The last columns
    give the colors of the \textit{HST} counterpart. For comparison, known PNe have a median
    $\log($[O\,{\sc iii}]/H$\alpha)$ of $+0.31$ and \hii\ regions of $-0.74$ (Figure~\ref{fig:ratio}).}
    \label{tab:cands}
    \footnotesize
    \setlength{\tabcolsep}{2.4pt}
    \begin{tabular}{lllccccccccccl}
        \hline
         & & & \multicolumn{3}{c}{MegaCam, 2020} & & \multicolumn{3}{c}{KPNO Mosaic, 2011--2014} & & \multicolumn{2}{c}{\textit{HST} colors} & \\
        \cline{4-6} \cline{8-10} \cline{12-13}
        Name & RA & Dec & $m_{5007}$ & \multicolumn{2}{c}{[O\,{\sc iii}] S/N} & & [O\,{\sc iii}] & H$\alpha$ & $\log$ & & F475W$-$ & F336W$-$ & Class \\
             & (J2000) & (J2000) & (mag) & $r=1\farcs5$ & $r=0\farcs8$ & & S/N & S/N & ([O\,{\sc iii}]/H$\alpha$) & & F814W & F475W & \\
        \hline
        M33A & 01:34:18.34 & $+$30:31:42.1 & 21.25 & 75 & 168 & & 31   & 21     & $+0.55$ & & $-1.25$ & $+0.56$ & PN \\
        M33B & 01:34:15.66 & $+$30:34:33.2 & 20.63 & 48 & 113 & & 33   & 4.4    & $+0.65$ & & $-1.41$ & $+0.94$ & PN \\
        M33C & 01:33:47.69 & $+$30:37:28.2 & 22.88 & 19 & 31 & & 8.1 & 3.4 & $-0.13$ & & $-1.72$ & $0.00$ & SNR candidate \\
        M33D & 01:33:42.35\tablenotemark{a} & $+$30:45:34.4 & & \multicolumn{2}{c}{44\tablenotemark{b}} & & 6.6 & 5.4 & $+0.36$ & & $+0.61$ & $+1.21$ & emission-line object \\
        M33E & 01:33:52.20\tablenotemark{a} & $+$30:35:25.1 & & \multicolumn{2}{c}{29\tablenotemark{b}} & & 11.1 & 3.2 & $+0.54$ & & $+1.40$ & $+1.27$ & probable \hii\ region \\
        M33F & 01:33:36.68 & $+$30:36:34.7 & 21.35 & 34 & 95  & & 12.8 & 8.8    & $-0.27$ & & $-0.55$ & $-0.41$ & emission-line object \\
        M33G & 01:33:39.98 & $+$30:38:06.1 & 21.80 & 29 & 75 & & 4.3 & $-0.9$ & & & $-0.59$ & $-0.33$ & emission-line object \\
        M33H\tablenotemark{c} & 01:34:18.36\tablenotemark{a} & $+$30:50:12.5 & 21.1--23.1 & 10 & 7 & & 12.2 & 0.7 & $>+1.05$ & & & & emission-line object \\
        M33I & 01:33:49.94\tablenotemark{a} & $+$30:36:35.8 & 22.6 & 16 & 46 & & 12.6 & 4.2 & $+0.64$ & & $+0.46$ & & emission-line object \\
        \hline
    \end{tabular}
    \tablecomments{The table omits the prefix of the catalog designations, which are UZAYMER M33A to
    UZAYMER M33I (Section~\ref{sec:chain}). The Mosaic S/N is measured
    against the scatter at nearby positions (Section~\ref{sec:nbdata}). M33G has no H$\alpha$ excess and
    therefore no ratio. The \textit{HST} counterpart of M33I has no F336W measurement in the PHATTER
    catalog.}
    \tablenotetext{a}{Position of the [O\,{\sc iii}] emission, which is offset from the candidate
    (Section~\ref{sec:chain}). The Mosaic columns refer to the candidate position.}
    \tablenotetext{b}{S/N in the stacked MegaCam image at the position of the emission. The apertures
    at the candidate position miss the offset emission, so no $m_{5007}$ is given.}
    \tablenotetext{c}{Near a MegaCam detector edge, so $m_{5007}$ is a range and the MegaCam S/N is
    uncertain (Section~\ref{sec:nbdata}). The ratio is a lower limit. The source lies outside the
    PHATTER photometric catalog.}
\end{table*}

\subsection{Two bright PNe}
\label{sec:new}

\begin{figure*}
    \centering
    \includegraphics[width=\textwidth]{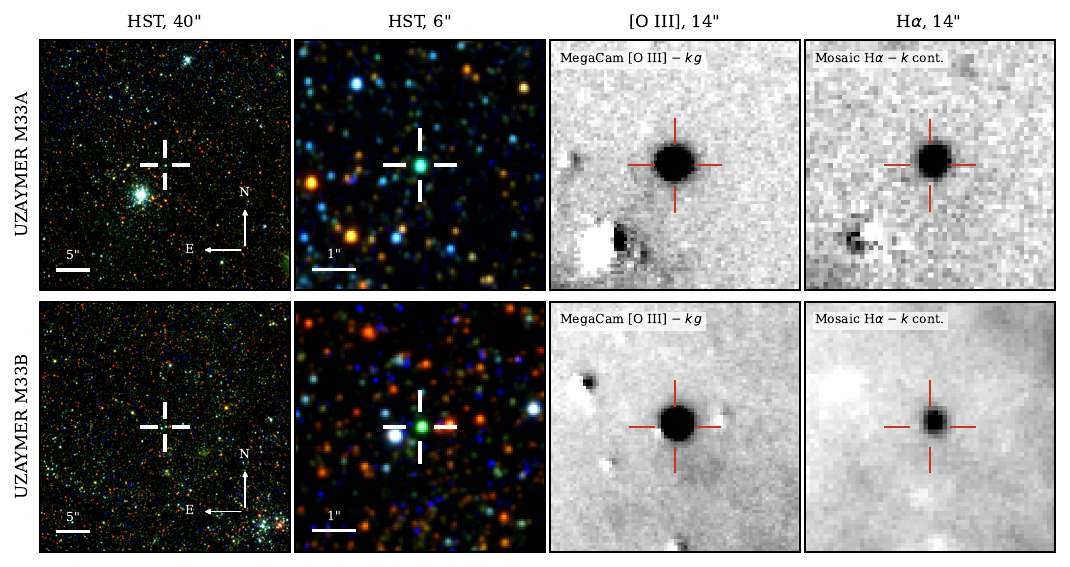}
    \caption{UZAYMER M33A (top) and M33B (bottom). From the left, the \textit{HST} color composite
    (F814W red, F475W green, F336W blue) over $40\arcsec$ and $6\arcsec$, the stacked MegaCam
    [O\,{\sc iii}] image after continuum subtraction, and the Mosaic H$\alpha$ image after continuum
    subtraction, both over $14\arcsec$ and in units of the pixel noise (from $-2$ to $+8$). The white
    ticks mark the \textit{HST} source and the red ticks the same position in the ground-based
    images. North is up and east is to the left.}
    \label{fig:cands}
\end{figure*}

M33A and M33B pass every test (Figure~\ref{fig:cands}). Both are among the brightest [O\,{\sc iii}] sources of the galaxy.
With $m_{5007} = 21.25$ and 20.63\,mag, they are 2.5 to 3 magnitudes above the completeness limit of
\citet{2004ApJ...614..167C}. The brightest PN in that catalog, their number 109, also has
$m_{5007} = 20.63$, and the next has 20.72, so M33B shares the bright end of the catalog within the
0.12\,mag error of our calibration (Section~\ref{sec:nbdata}).

Their emission is real and stable. In MegaCam, M33A shows the excess in all 12 [O\,{\sc iii}]
exposures and M33B in all 8 that cover it, and the 2011 Mosaic images, taken nine years earlier with
another camera and filter, detect both at an S/N above 30. The excess grows with aperture as for a
point source. H$\alpha$ exceeds twice the local scatter in every one of the 15 and 19 single exposures, and the ratios
$\log($[O\,{\sc iii}]/H$\alpha) = +0.55$ and $+0.65$ lie in the upper half of the known PNe of M33
and above all 23 \hii\ regions we measured.

On \textit{HST} both are single point sources, with F475W widths of 1.13 and 1.12 times those of
nearby stars, within the range of the known PNe. At the distance of M33 this limits their intrinsic
size to about 0.3\,pc, which is typical of PNe. Their colors are those of PNe in both indices. With
F475W$-$F814W of $-1.25$ and $-1.41$ they lie in the color--magnitude box of
\citet{2014ApJ...792..121V}, and with F336W$-$F475W of $+0.56$ and $+0.94$ they are redder in the UV
than a hot star by more than 1.5 magnitudes, as expected when [O\,{\sc iii}] dominates F475W.
Ground-based colors can mislead here. The LGGS $B-V$ of M33B is $-0.86$, bluer than any star,
and \textit{HST} shows neighbors that are blended with it at ground-based resolution, so this color is
most likely an artifact of the blend. We also measured how closely each \textit{HST} counterpart
matches a typical PN in F475W and color, with the same terms as for UZAYMER M31A in Paper~I.
This match index is lower for a closer match. It is 0.37 to 0.59 for M33A and 0.57 to 0.72 for M33B, depending on
the reference sample of PNe, which places both in the best class of \citet{2014ApJ...792..121V} and
\citet{2019A&A...624A.132B} and makes them at least as secure as M31A (0.73).

M33A, however, has a catalog entry. NED lists an \hii\ region, CPSDP Z188a, $2\farcs2$ from it, from
the photographic H$\alpha$ survey of \citet{1987A&A...174...28C}, and within $4\farcs5$ our
[O\,{\sc iii}] and H$\alpha$ images show no other emission source, so the entry is very likely the
same object. That survey listed 748 discrete H$\alpha$ sources from photographic plates, without
spectra or [O\,{\sc iii}], so its label only says that the source emits H$\alpha$, and it does not
exclude a compact PN. Our spectrum shows that the source is a PN (Section~\ref{sec:specA}). M33B has no nebular or emission-line entry in VizieR within $3\arcsec$, and the nearest cataloged
source within $30\arcsec$ is an extended radio source $6\farcs2$ away.

\subsection{A spectrum of M33B}
\label{sec:spec}

We observed M33B with the TFOSC spectrograph on the 1.5-m RTT150 telescope at the T\"UB\.ITAK National
Observatory on the nights of 2026 November 7 and December 8. The slit was $2\farcs4$ wide and ran from
east to west, since the instrument has no rotator. In November we took two exposures of 1\,h in the
blue (3800 to 5950\,\AA), the second at high airmass. In the red (6200 to 8250\,\AA) we use one
exposure of 1\,h from each night. We left out two more red exposures: a short one in November at high
airmass, which adds little weight and disagrees with the others in \sii, and one in December in which
the source had moved off the slit. The
reduction followed the usual steps of bias subtraction, flat-fielding, cosmic-ray removal and a
wavelength solution from Fe--Ar arcs tied to night-sky lines. We also removed a fixed pattern of the
detector, which we measured from the long exposures of each night. Along the slit, M33B sits on diffuse
emission from the disk of M33. In each column we therefore fitted the sky and this emission with a
smooth curve, together with a Gaussian for the compact source, and weighted the fit by the noise of
each pixel \citep{1986PASP...98..609H}. The errors we quote follow from this noise and are statistical
only. The flux scale comes from the standard star G191-B2B \citep{2014PASP..126..711B}, observed in
November, with a correction for the light that falls outside the slit. Since the share of light that
enters the slit differs between the nights, we combine the two red exposures for line ratios only.

\begin{figure*}
    \centering
    \includegraphics[width=\textwidth]{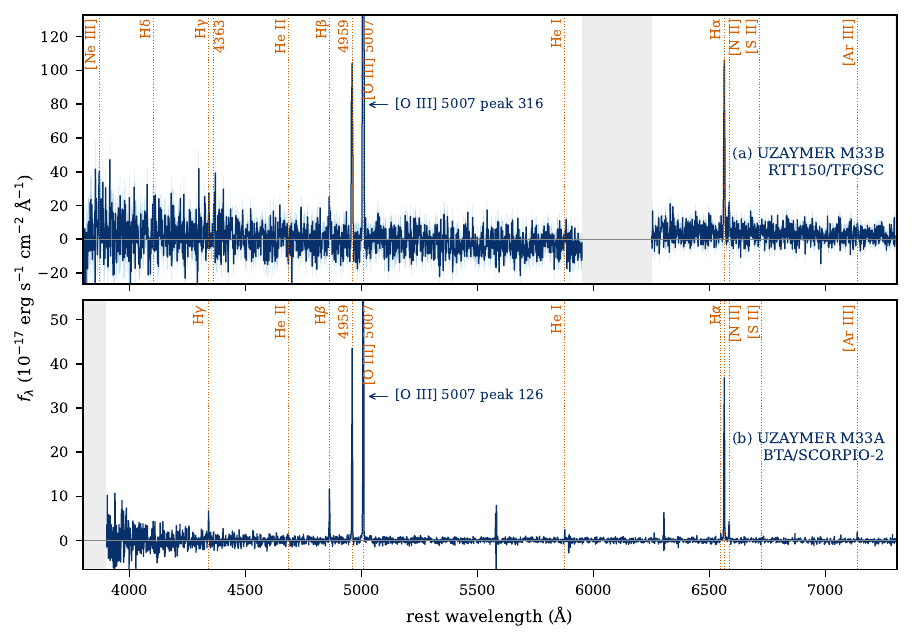}
    \caption{Spectra of the two candidates that we confirm as PNe, in the rest frame. (a) The RTT150/TFOSC
    spectrum of UZAYMER M33B. The blue part combines two 1-h exposures from 2026 November 7, and the red
    part one 1-h exposure from each of the nights of November 7 and December 8, scaled to the H$\alpha$
    flux of the November exposure. The shaded band shows the $1\sigma$ error. (b) The BTA/SCORPIO-2
    spectrum of UZAYMER M33A, from six exposures of 2026 December 3 with a total of 45\,min. Its fluxes
    are not corrected for slit losses, and the lines near 5577 and 6300\,\AA\ are residuals of night-sky
    lines. In both panels the flux scale is cut above H$\alpha$, the arrow gives the peak of
    [O\,{\sc iii}]\,$\lambda5007$, and dotted lines mark the lines. In (a), the gray band is the gap
    between the two grisms, and the red part is shown up to 7300\,\AA, where the M33A spectrum ends. In
    (b), the gray band below 3900\,\AA\ is noise and is not shown.}
    \label{fig:spec}
\end{figure*}

The spectrum (Figure~\ref{fig:spec}a) is dominated by [O\,{\sc iii}]\,$\lambda5007$, detected at an
S/N of 71, and [O\,{\sc iii}]\,$\lambda4959$ appears at $0.30 \pm 0.01$ of its strength, 10\% below
the value of 0.335 set by atomic physics, so the line ratios may carry systematic errors of this size
beyond the statistical errors we quote. The two lines give a heliocentric velocity of
$-186 \pm 3$\,km\,s$^{-1}$, close to the range of $-116$ to $-174$\,km\,s$^{-1}$ of the five cataloged PNe within
$3\arcmin$ \citep{2004ApJ...614..167C}, so the source belongs to M33 and is not a background galaxy.
H$\beta$ is detected at $4.3\sigma$, which places [O\,{\sc iii}]\,$\lambda5007$/H$\beta$ above 11 at
$3\sigma$. \hii\ regions rarely reach such a ratio, so this rules out an \hii\ region. In the
November spectrum, H$\alpha$ gives [O\,{\sc iii}]/H$\alpha$ above 3.7 at $3\sigma$. No continuum is detected, He\,{\sc ii}\,$\lambda4686$
stays below 4\% of $\lambda5007$, and [O\,{\sc iii}]\,$\lambda4363$ stays below 8\%,
whereas the dense nebulae of symbiotic stars show a strong $\lambda4363$ line. The [O\,{\sc iii}] flux,
corrected for slit losses, gives $m_{5007} = 20.4 \pm 0.2$, in agreement with the imaging.

The Balmer lines come with a caveat. They sit on structured diffuse emission along the slit, and their
fluxes depend on how we model this background. When we widen the fitted part of the slit from
$\pm36\arcsec$ to $\pm55\arcsec$, H$\beta$ changes by up to a factor of two and H$\alpha$ by up to a
factor of four, while [O\,{\sc iii}] changes by less than 5\%. The ratios that involve H$\beta$
or H$\alpha$ are therefore indicative, although [O\,{\sc iii}]/H$\beta$ would still be above 5 if
H$\beta$ were twice as bright. In the combined red spectrum, \nii\,$\lambda6583$/H$\alpha$ is
$0.17 \pm 0.03$ and \sii/H$\alpha$ is $0.05 \pm 0.04$, below 0.16 at $3\sigma$. This is far below the
value of 0.4 used to find SNRs \citep{1973ApJ...180..725M}, and it would stay below it even if the
\sii\ flux were twice as high. M33B is also unresolved on \textit{HST}, while the remnants of M33 are
typically tens of parsecs across. We therefore class M33B as a PN in M33.

\subsection{A spectrum of M33A}
\label{sec:specA}

M33A was observed on the night of 2026 December 3 with the SCORPIO-2 spectrograph
\citep{2011BaltA..20..363A} on the 6-m BTA telescope of the Special Astrophysical Observatory. The
VPHG1200@540 grism covers 3670 to 7300\,\AA\ at a resolution of about 3\,\AA. The slit was
$0\farcs5$ wide, at a position angle of $49\fdg3$, and the six exposures add up to 45\,min. The
seeing was $1\farcs6$ to $2\farcs8$, so much of the light fell outside the narrow slit, and the
absolute fluxes are not corrected for this loss. Our [O\,{\sc iii}] flux is 2.3 times below the value
from the images. The slope of the spectrum, however, is reproduced to a few percent, so the line
ratios, including H$\alpha$/H$\beta$, are reliable.

The spectrum (Figure~\ref{fig:spec}b) looks like that of M33B. [O\,{\sc iii}]\,$\lambda5007$ is
the strongest line, and $\lambda4959$ has $0.333 \pm 0.004$ of its strength. The ratio
[O\,{\sc iii}]\,$\lambda5007$/H$\beta$ is $11.5 \pm 0.5$, which rules out an \hii\ region. The four
strongest lines give a heliocentric velocity of $-165$\,km\,s$^{-1}$, and they agree within
1.4\,km\,s$^{-1}$. The two cataloged PNe within $1\arcmin$ have $-154$ and $-159$\,km\,s$^{-1}$
\citep{2004ApJ...614..167C}, so M33A also belongs to M33. The red lines are weak.
\nii\,$\lambda6583$/H$\alpha$ is 0.13, and \sii/H$\alpha$ is 0.035, with a $3\sigma$ upper limit
of 0.06. This is far below the value of 0.4 used to find SNRs \citep{1973ApJ...180..725M}.
[O\,{\sc iii}]\,$\lambda4363$ is not detected and stays below 2.2\% of $\lambda5007$ at
$3\sigma$, so M33A is not the dense nebula of a symbiotic star. He\,{\sc ii}\,$\lambda4686$ is only
marginally detected, at $0.09 \pm 0.04$ of H$\beta$. H$\alpha$/H$\beta$ is 3.6, which suggests modest extinction with
$c($H$\beta) \approx 0.35$. Along the slit, M33A is not resolved, since its width of $2\farcs5$
matches the seeing. We therefore class M33A as a PN in M33. With M33B, it is the second source from
our list that a spectrum confirms as a PN.

\subsection{A supernova remnant candidate}
\label{sec:snr}

M33C lies in an area covered by a MUSE cube, and its spectrum shows that it is not a PN.
In an aperture of $0\farcs8$ radius we measure
$\log($[O\,{\sc iii}]\,$\lambda5007$/H$\beta) = 0.66$, \nii\,$\lambda6583$/H$\alpha = 0.30$ and
\sii\,$\lambda\lambda6716,6731$/H$\alpha = 0.45$, together with \oi\,$\lambda6300$ at an S/N of 6.7. For
comparison, the known PN 68 of \citet{2004ApJ...614..167C} in the same kind of cube shows
$\log($[O\,{\sc iii}]/H$\beta) = 1.17$, $\log($\nii/H$\alpha) = -0.82$ and no \sii. A ratio of \sii\
to H$\alpha$ above 0.4 is the classical optical criterion for an SNR \citep{1973ApJ...180..725M},
and \oi\ arises in the cooling gas behind a shock. The \sii\ doublet ratio of 1.33 indicates a low
density. On \textit{HST} the source is faint, with F475W 1.5 magnitudes below the value expected
from $m_{5007}$ for a PN. No SNR is listed within $15\arcsec$ in the M33 catalogs of
\citet{1999ApJS..120..247G}, \citet{2010ApJS..187..495L}, \citet{2014ApJ...793..134L},
\citet{2018ApJ...855..140L} and \citet{2023ApJ...949...32K}. We therefore propose it as a new SNR
candidate. No X-ray or radio source is cataloged within $10\arcsec$ of it in the \textit{Chandra}
survey of \citet{2011ApJS..193...31T}, the \textit{XMM-Newton} remnants of \citet{2017MNRAS.472..308G}
or the JVLA survey of \citet{2019ApJS..241...37W}. Diffuse ionized gas can also give a high \sii\
ratio, however, so confirmation still needs X-ray or radio emission or a broad line profile.

\begin{figure*}
    \centering
    \includegraphics[width=\textwidth]{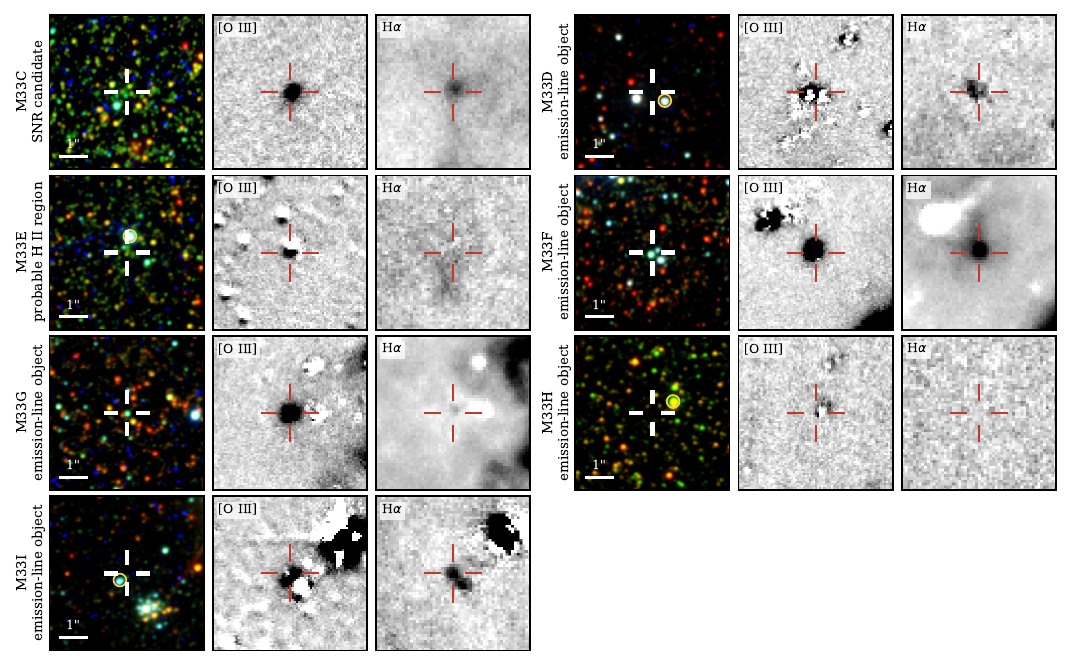}
    \caption{The named sources M33C to M33I. For each source, the \textit{HST} color composite over
    $6\arcsec$ (F814W red, F475W green, F336W blue), the stacked MegaCam [O\,{\sc iii}] image and the
    Mosaic H$\alpha$ image after continuum subtraction, both over $14\arcsec$ and in units of the pixel
    noise. All panels are centered on the [O\,{\sc iii}] emission, and where the detector placed its
    candidate more than $0\farcs3$ away, a yellow circle marks that position. North is up and east is
    to the left.}
    \label{fig:named}
\end{figure*}

\subsection{A probable \hii\ region and emission-line objects}
\label{sec:others}

The remaining named sources are shown in Figure~\ref{fig:named}. Only M33E has a spectrum that
points to an \hii\ region. Its emission lies $0\farcs6$ from a hot, bright star that the detector
had ranked, on a faint and reddish source, and $1\farcs1$ from a member of an OB association. Its
MUSE spectrum gives $\log($\nii/H$\alpha) \approx -0.7$ and $\log($\sii/H$\alpha) \approx -0.5$,
typical of an \hii\ region, although MUSE detects its [O\,{\sc iii}] only weakly, which we could
not explain, and its [O\,{\sc iii}]/H$\alpha$ ratio of $+0.54$ lies within the range of PNe. We
therefore class it as a probable \hii\ region.

M33D and M33F have no spectra, and their evidence points in different directions, so we list them
as emission-line objects. M33D has a ratio of $+0.36$, within the range of PNe, but like M33E its
emission lies about $0\farcs6$ from a hot, bright star, on a faint and reddish source, $1\farcs1$
from a cataloged blue star of $V = 17.65$ and $0\farcs5$ from a far-UV source. M33F has its
[O\,{\sc iii}] exactly on an unresolved \textit{HST} source in both epochs, but its H$\alpha$, which
exceeds twice the scatter in all 19 exposures, gives a ratio within the range of \hii\ regions, its colors fall between those of a PN and a hot
star, and a \textit{Spitzer} young stellar object candidate is cataloged $0\farcs1$ away. Both may
be compact \hii\ regions, but only spectra can show it.

M33G and M33H show strong [O\,{\sc iii}], M33G in the MegaCam images and M33H in the 2011 images,
but no H$\alpha$, which fits
neither a normal PN nor an \hii\ region. M33G has $m_{5007} = 21.80$, yet in all 18 H$\alpha$
exposures its continuum-subtracted flux is negative, whereas known PNe of similar $m_{5007}$ are
detected in H$\alpha$ at a median S/N of about 8, and the 2011 epoch detects it only weakly. Its \textit{HST} counterpart is bluer in F336W$-$F475W
than the PNe, and an eclipsing binary is cataloged $2\farcs6$ away. A star with H$\alpha$ absorption
lying on emission could produce this pattern, but we have not tested it. M33H has no H$\alpha$ in any
of its 15 exposures, so its ratio is a lower limit computed with twice the H$\alpha$ scatter, and it lies outside the PHATTER photometric catalog, so its colors are unknown.
M33I is diffuse, with an [O\,{\sc iii}] width of about $1\arcsec$ in the stacked image, $0\farcs4$
from a hot star in a region of star clusters. Its H$\alpha$ is weak, but its ratio of $+0.64$ lies
within the range of PNe. We also list these three as emission-line objects of unknown nature.

\section{Discussion}
\label{sec:disc}

\subsection{Why were the two sources missed?}
\label{sec:missed}

M33A and M33B lie inside the area surveyed by \citet{2004ApJ...614..167C} and are 2.5 to 3
magnitudes brighter than its completeness limit, so faintness cannot explain why they are missing.
Their survey selected unresolved [O\,{\sc iii}] sources with little or no continuum and, to remove
\hii\ regions, also rejected sources whose broad-band magnitude was as bright as that of an early-type
star, which would ionize a compact \hii\ region. A PN this bright in [O\,{\sc iii}], however, is
itself bright in broad bands, because the line falls inside them. Through the Mosaic $V$ and $B$
filters of the LGGS, with transmission curves from the SVO Filter Profile Service
\citep{2012ivoa.rept.1015R,2020sea..confE.182R,2024A&A...689A..93R}, the lines of M33A alone give $V \approx 21.2$ and
$B \approx 22.9$. Its measured LGGS $V = 21.08$ therefore comes mostly from the lines, while about half
of its $B = 22.15$ is continuum, and this $B$ corresponds to an early B star at the distance of M33. We
therefore suggest that the brightest PNe of M33 can fail such a continuum test and be classified as
\hii\ regions. M33A is such a case, since a photographic H$\alpha$ survey listed it as an \hii\
region, and our spectrum shows a PN. M33B is blended with neighbors at
ground-based resolution, and its LGGS $B$ of 19.7 is 2.5 magnitudes brighter than its lines alone, so
the blend adds continuum in the same way. We have not tested this
reading on the published photometry, and it remains a hypothesis. If it holds, other bright PNe of
M33 may be cataloged as \hii\ regions. A search for such sources among the cataloged \hii\ regions
with an [O\,{\sc iii}] excess in our lists found no further case, since all other candidates either
have spectra classifying them as \hii\ regions or lack H$\alpha$ and a second [O\,{\sc iii}] epoch.

Our search found the two PNe because it does not use such a continuum test. The [O\,{\sc iii}] line
that makes them bright in ground-based broad bands also makes them very blue in F475W$-$F814W, and
on \textit{HST} both are unresolved, so they look like the PNe on which the detector was trained.
Broad-band \textit{HST} images can therefore complement narrow-band surveys at the bright end of
the PN population, where continuum tests may remove PNe.

\subsection{What the transfer shows}
\label{sec:transfer}

The detectors were trained only on M31, yet in M33 they recover the cataloged PNe near the top of
the list and lead to new emission-line sources, two of them PNe confirmed by spectra. The transfer
therefore works where the inputs resemble those of training, but the UV bands show where it may
fail. Their bright tail differs between the galaxies for a physical reason, and a shared percentile
stretch passes this difference to every channel of a crop. The shift became visible only in the
number of detections per window, not in any score on labels, which in M33 are too few to measure it.
For detectors applied to new galaxies we therefore suggest comparing the input distributions band
by band before the survey. Bands whose bright end is set by young stars, such as the UV bands here,
are the most likely to shift. For PNe, whose signal lies in the optical bands, leaving such bands out
is a simple remedy, although we did not measure what it costs in M33. Our members start from weights trained on everyday images. Encoders
pre-trained on astronomical images might transfer better between galaxies, as discussed in
Paper~I, but we have not tested this in the detector.

\subsection{Limitations}
\label{sec:limits}

Our follow-up is incomplete in several ways. Of the first 1000 candidates, 394 beyond rank 400 have
no exposure-level cosmic-ray check, and only the sources with an [O\,{\sc iii}] excess were followed
up, so PNe with weak [O\,{\sc iii}] among the candidates remain unexamined. The spectrum of M33A was
taken through a narrow slit in variable seeing, so its absolute fluxes are uncertain, although its
line ratios are not. For
M33B, the Balmer fluxes, and with them the ratios to H$\alpha$, depend on the model of the diffuse
background (Section~\ref{sec:spec}). The recovery of cataloged PNe falls steeply below $m_{5007} = 23$
(Section~\ref{sec:recovery}), so the search is incomplete for fainter PNe. Finally,
the ensemble without UV was chosen after the shift had been seen in M33. Its members and the rule
that combined them come from M31, but the decision to leave out UV was not.

\subsection{Future work}
\label{sec:followup}

To confirm the other named sources, we plan to apply for telescope time and take their spectra, and
we are seeking collaborations with larger telescopes for this. We will also try to train a deep-learning detector on M33 itself, to test
how far its few cataloged PNe can go as training labels. Finally, we will continue the search in
other galaxies with \textit{HST} broad-band imaging.

\section{Conclusions}
\label{sec:concl}

We applied a deep-learning search for PNe, trained on \textit{HST} images of M31, to the PHATTER
mosaics of M33 without retraining. The UV bands of M33 are several times brighter at their bright
end, most likely because its population is younger, and detectors that use them would see inputs
outside their training range. We therefore surveyed M33 with an ensemble of the same design that
sees only the optical bands. It places 19 cataloged PNe and 5 possible PNe in its top 50, and no
candidate we checked is a cosmic ray, as expected from the outlier rejection of the PHATTER mosaics.

Of 58 uncataloged sources with an [O\,{\sc iii}] excess, nine survive a chain of tests against
independent data, and we name them UZAYMER M33A to M33I. Two of them, M33A and M33B, meet every PN
criterion we could apply. They are unresolved on \textit{HST}, have the colors of PNe, show
[O\,{\sc iii}] in two epochs nine years apart, and have [O\,{\sc iii}]/H$\alpha$ ratios within the range of
the PNe of M33. Long-slit spectra of both show the [O\,{\sc iii}] doublet at the velocity of M33
and an [O\,{\sc iii}]/H$\beta$ ratio above 11, which confirms them as PNe. With $m_{5007}$ of 21.25 and
20.63\,mag, both sources lie at the bright end of the PN luminosity function. M33A was previously
cataloged as an H$\alpha$ source in a photographic survey. That two PNe this bright were missed
suggests that continuum tests aimed at \hii\ regions can remove the brightest PNe. The MUSE line
ratios of M33C are consistent with those of an SNR, although no SNR has been cataloged at its
position. Of the remaining six sources, one is a probable compact \hii\ region and five are
emission-line objects of uncertain nature. Further spectra covering \nii\ and \sii\ are needed to
establish their nature.

\begin{acknowledgments}
This work was supported by the Scientific and Technological Research Council of T\"urkiye
(T\"UB\.{I}TAK) under Grant No. 125F455. In this study, observational data obtained within the
scope of the project numbered 26BRTT150-3034, conducted using the RTT150 Telescope and the TFOSC
system at the TUG (T\"UB\.{I}TAK National Observatory, Antalya) site under the T\"urkiye National
Observatories, have been utilized, and we express our gratitude for the invaluable support provided
by the T\"urkiye National Observatories and their personnel.
Observations with the SAO RAS telescopes are supported by the Ministry of Science and Higher
Education of the Russian Federation. The renovation of telescope equipment is currently provided
within the national project ``Science and Universities''. The BTA data reduction was performed as
part of the SAO RAS government contract approved by the Ministry of Science and Higher Education of
the Russian Federation.
We used the large language model Claude Opus 5.5 to help prepare the analysis code and
to write this paper. The authors checked the code, the results and the text, and take full
responsibility for them.

This research has made use of the SIMBAD database and the VizieR catalogue access tool, operated at
CDS, Strasbourg, France, and of the NASA/IPAC Extragalactic Database (NED). It is based on
observations made with the NASA/ESA \textit{Hubble Space Telescope}, obtained from the Mikulski
Archive for Space Telescopes (MAST), on observations obtained with MegaPrime/MegaCam at the
Canada--France--Hawaii Telescope, retrieved from the Canadian Astronomy Data Centre, on data from
the NOIRLab Astro Data Archive, and on data obtained from the ESO Science Archive Facility.
This research has made use of the SVO Filter Profile Service ``Carlos Rodrigo'', funded by
MCIN/AEI/10.13039/501100011033/ through grant PID2023-146210NB-I00.
\end{acknowledgments}

\section*{Data availability}
The \textit{HST} mosaics, the MegaCam, Mosaic and MUSE data are public in the archives named in
Section~\ref{sec:data}. The code of the detectors and the weights of the four members of the
ensemble used here are archived on Zenodo \citep{pndetector_zenodo}. The top 400 candidates of our
list are provided as a machine-readable table, with their positions, scores, catalog matches,
cosmic-ray checks and MegaCam [O\,{\sc iii}] measurements.
Table~\ref{tab:cands} is also provided as a machine-readable table. \textit{HST} cutouts of the 400
candidates, together with the table, are archived on Zenodo
\dataset[doi:10.5281/zenodo.25328976]{\doi{10.5281/zenodo.25328976}}.

\facilities{HST(ACS, WFC3), CFHT(MegaPrime), Mayall(Mosaic), VLT:Yepun(MUSE), RTT150(TFOSC), BAT(SCORPIO-2),
    MAST, Astro Data Archive, CDS, NED}

\software{pn-detector,
          PyTorch, %
          NumPy, %
          SciPy, %
          Astropy, %
          Matplotlib} %

\bibliographystyle{aasjournalv7}
\bibliography{m33}

\begin{thebibliography}{}
\expandafter\ifx\csname natexlab\endcsname\relax\def\natexlab#1{#1}\fi
\providecommand{\url}[1]{\href{#1}{#1}}
\providecommand{\dodoi}[1]{doi:~\href{http://doi.org/#1}{\nolinkurl{#1}}}
\providecommand{\doeprint}[1]{\href{http://ascl.net/#1}{\nolinkurl{http://ascl.net/#1}}}
\providecommand{\doarXiv}[1]{\href{https://arxiv.org/abs/#1}{\nolinkurl{https://arxiv.org/abs/#1}}}

% type= article
\bibitem[{V.~L. {Afanasiev} \& A.~V. {Moiseev}(2011){Afanasiev} \&
  {Moiseev}}]{2011BaltA..20..363A}
{Afanasiev}, V.~L., \& {Moiseev}, A.~V. 2011, \bibinfo{title}{{Scorpio on the 6
  m Telescope: Current State and Perspectives for Spectroscopy of Galactic and
  Extragalactic Objects},} Baltic Astronomy, 20, 363,
  \dodoi{10.1515/astro-2017-0305}

% type= article
\bibitem[{S. {Alexeeva} \& G. {Zhao}(2022){Alexeeva} \&
  {Zhao}}]{2022ApJ...925...76A}
{Alexeeva}, S., \& {Zhao}, G. 2022, \bibinfo{title}{{Spectroscopic Study of M33
  with the LAMOST Survey. I. Chemical Gradients from Nebulae},} \apj, 925, 76,
  \dodoi{10.3847/1538-4357/ac38ab}

% type= article
\bibitem[{Y.~C. {At{\i}lgan} {et~al.}(2026{\natexlab{a}}){At{\i}lgan},
  {Demirci}, {Aksaker}, {Elmas}, {Sar{\i}g{\"u}l}, \&
  {Aky{\"u}z}}]{2026arXiv261024554A}
{At{\i}lgan}, Y.~C., {Demirci}, A., {Aksaker}, N., {et~al.} 2026{\natexlab{a}},
  \bibinfo{title}{{Newly Identified Planetary Nebula Candidates in M31 using
  Deep-Learning Search of Hubble Space Telescope Images},} arXiv e-prints,
  arXiv:2610.24554.
\newblock \doarXiv{2610.24554}

% type=
\bibitem[{Y.~C. {At{\i}lgan} {et~al.}(2026{\natexlab{b}}){At{\i}lgan},
  {Demirci}, {Aksaker}, {Elmas}, {Sar{\i}g{\"u}l}, \&
  {Aky{\"u}z}}]{pndetector_zenodo}
{At{\i}lgan}, Y.~C., {Demirci}, A., {Aksaker}, N., {et~al.} 2026{\natexlab{b}},
  pn-detector: planetary nebula detection in HST broad-band images, Zenodo,
  \dodoi{10.5281/zenodo.25087405}

% type= inproceedings
\bibitem[{R. {Bacon} {et~al.}(2010){Bacon}, {Accardo}, {Adjali}, {Anwand},
  {Bauer}, {Biswas}, {Blaizot}, {Boudon}, {Brau-Nogue}, {Brinchmann}, \&
  et~al.}]{2010SPIE.7735E..08B}
{Bacon}, R., {Accardo}, M., {Adjali}, L., {et~al.} 2010, \bibinfo{title}{{The
  MUSE second-generation VLT instrument},} in Society of Photo-Optical
  Instrumentation Engineers (SPIE) Conference Series, Vol. 7735, Ground-based
  and Airborne Instrumentation for Astronomy III, ed. I.~S. {McLean}, S.~K.
  {Ramsay}, \& H.~{Takami}, 773508, \dodoi{10.1117/12.856027}

% type= article
\bibitem[{F. {Belfiore} {et~al.}(2025){Belfiore}, {Ginolfi}, {Blanc},
  {Boquien}, {Chevance}, {Congiu}, {Glover}, {Groves}, {Klessen}, {Eduardo
  M{\'e}ndez-Delgado}, \& {Williams}}]{2025A&A...694A.212B}
{Belfiore}, F., {Ginolfi}, M., {Blanc}, G., {et~al.} 2025,
  \bibinfo{title}{{Machine learning the gap between real and simulated nebulae:
  A domain-adaptation approach to classify ionised nebulae in nearby
  galaxies},} \aap, 694, A212, \dodoi{10.1051/0004-6361/202451934}

% type= article
\bibitem[{S. {Bhattacharya} {et~al.}(2019){Bhattacharya}, {Arnaboldi},
  {Hartke}, {Gerhard}, {Comte}, {McConnachie}, \&
  {Caldwell}}]{2019A&A...624A.132B}
{Bhattacharya}, S., {Arnaboldi}, M., {Hartke}, J., {et~al.} 2019,
  \bibinfo{title}{{The survey of planetary nebulae in Andromeda (M 31). I.
  Imaging the disc and halo with MegaCam at the CFHT},} \aap, 624, A132,
  \dodoi{10.1051/0004-6361/201834579}

% type= article
\bibitem[{R.~C. {Bohlin} {et~al.}(2014){Bohlin}, {Gordon}, \&
  {Tremblay}}]{2014PASP..126..711B}
{Bohlin}, R.~C., {Gordon}, K.~D., \& {Tremblay}, P.-E. 2014,
  \bibinfo{title}{{Techniques and Review of Absolute Flux Calibration from the
  Ultraviolet to the Mid-Infrared},} \pasp, 126, 711, \dodoi{10.1086/677655}

% type= inproceedings
\bibitem[{O. {Boulade} {et~al.}(2003){Boulade}, {Charlot}, {Abbon}, {Aune},
  {Borgeaud}, {Carton}, {Carty}, {Da Costa}, {Deschamps}, {Desforge}, \&
  et~al.}]{2003SPIE.4841...72B}
{Boulade}, O., {Charlot}, X., {Abbon}, P., {et~al.} 2003,
  \bibinfo{title}{{MegaCam: the new Canada-France-Hawaii Telescope wide-field
  imaging camera},} in Society of Photo-Optical Instrumentation Engineers
  (SPIE) Conference Series, Vol. 4841, Instrument Design and Performance for
  Optical/Infrared Ground-based Telescopes, ed. M.~{Iye} \& A.~F.~M. {Moorwood}
  (SPIE), 72--81, \dodoi{10.1117/12.459890}

% type= article
\bibitem[{C. {Bracci} {et~al.}(2025){Bracci}, {Belfiore}, {Ginolfi}, {Feltre},
  {Mannucci}, {Marconi}, {Cresci}, {Bertola}, {Bombini}, {Ceci}, \&
  et~al.}]{2025A&A...697A.148B}
{Bracci}, C., {Belfiore}, F., {Ginolfi}, M., {et~al.} 2025,
  \bibinfo{title}{{Classifying spectra of emission-line regions with neural
  networks: An application to integral field spectroscopic data of M33},} \aap,
  697, A148, \dodoi{10.1051/0004-6361/202554196}

% type= article
\bibitem[{R. {Ciardullo} {et~al.}(2004){Ciardullo}, {Durrell}, {Laychak},
  {Herrmann}, {Moody}, {Jacoby}, \& {Feldmeier}}]{2004ApJ...614..167C}
{Ciardullo}, R., {Durrell}, P.~R., {Laychak}, M.~B., {et~al.} 2004,
  \bibinfo{title}{{The Planetary Nebula System of M33},} \apj, 614, 167,
  \dodoi{10.1086/423414}

% type= article
\bibitem[{R. {Ciardullo} {et~al.}(1989){Ciardullo}, {Jacoby}, {Ford}, \&
  {Neill}}]{1989ApJ...339...53C}
{Ciardullo}, R., {Jacoby}, G.~H., {Ford}, H.~C., \& {Neill}, J.~D. 1989,
  \bibinfo{title}{{Planetary Nebulae as Standard Candles. II. The Calibration
  in M31 and Its Companions},} \apj, 339, 53, \dodoi{10.1086/167275}

% type= article
\bibitem[{G. {Courtes} {et~al.}(1987){Courtes}, {Petit}, {Sivan}, {Dodonov}, \&
  {Petit}}]{1987A&A...174...28C}
{Courtes}, G., {Petit}, H., {Sivan}, J.~P., {Dodonov}, S., \& {Petit}, M. 1987,
  \bibinfo{title}{{H-alpha survey of M 33 with the six-meter telescope :
  morphology of the general diffuse emission, evidence for a chaotic medium of
  bubbles and filaments.},} \aap, 174, 28

% type= article
\bibitem[{W.~L. {Freedman} {et~al.}(1991){Freedman}, {Wilson}, \&
  {Madore}}]{1991ApJ...372..455F}
{Freedman}, W.~L., {Wilson}, C.~D., \& {Madore}, B.~F. 1991,
  \bibinfo{title}{{New Cepheid Distances to Nearby Galaxies Based on BVRI CCD
  Photometry. II. The Local Group Galaxy M33},} \apj, 372, 455,
  \dodoi{10.1086/169991}

% type= article
\bibitem[{R. {Galera-Rosillo} {et~al.}(2018){Galera-Rosillo}, {Corradi}, \&
  {Mampaso}}]{2018A&A...612A..35G}
{Galera-Rosillo}, R., {Corradi}, R.~L.~M., \& {Mampaso}, A. 2018,
  \bibinfo{title}{{A deep narrowband survey for planetary nebulae at the
  outskirts of M 33},} \aap, 612, A35, \dodoi{10.1051/0004-6361/201731383}

% type= article
\bibitem[{K. {Garofali} {et~al.}(2017){Garofali}
  {et~al.}}]{2017MNRAS.472..308G}
{Garofali}, K., {et~al.} 2017, \bibinfo{title}{{Supernova remnants in M33:
  X-ray properties as observed by XMM-Newton},} \mnras, 472, 308,
  \dodoi{10.1093/mnras/stx1905}

% type= article
\bibitem[{S.~M. {Gordon} {et~al.}(1999){Gordon}, {Duric}, {Kirshner}, {Goss},
  \& {Viallefond}}]{1999ApJS..120..247G}
{Gordon}, S.~M., {Duric}, N., {Kirshner}, R.~P., {Goss}, W.~M., \&
  {Viallefond}, F. 1999, \bibinfo{title}{{A New Sample of Radio-selected and
  Optically Confirmed Supernova Remnants in M33},} \apjs, 120, 247,
  \dodoi{10.1086/313175}

% type= inproceedings
\bibitem[{K. {He} {et~al.}(2016){He}, {Zhang}, {Ren}, \&
  {Sun}}]{2016cvpr.confE...1H}
{He}, K., {Zhang}, X., {Ren}, S., \& {Sun}, J. 2016, \bibinfo{title}{{Deep
  Residual Learning for Image Recognition},} in 2016 IEEE Conference on
  Computer Vision and Pattern Recognition (CVPR) (IEEE), 770--778,
  \dodoi{10.1109/CVPR.2016.90}

% type= article
\bibitem[{K. {Horne}(1986){Horne}}]{1986PASP...98..609H}
{Horne}, K. 1986, \bibinfo{title}{{An optimal extraction algorithm for CCD
  spectroscopy.},} \pasp, 98, 609, \dodoi{10.1086/131801}

% type= article
\bibitem[{B. {Koplitz} {et~al.}(2023){Koplitz}, {Johnson}, {Williams},
  {D{\'\i}az-Rodr{\'\i}guez}, {Murphy}, {Lazzarini}, {Guzman}, {Dalcanton},
  {Dolphin}, \& {Durbin}}]{2023ApJ...949...32K}
{Koplitz}, B., {Johnson}, J., {Williams}, B.~F., {et~al.} 2023,
  \bibinfo{title}{{The Masses of Supernova Remnant Progenitors in M33},} \apj,
  949, 32, \dodoi{10.3847/1538-4357/acc249}

% type= article
\bibitem[{K.~B. {Kwitter} \& R.~B.~C. {Henry}(2022){Kwitter} \&
  {Henry}}]{2022PASP..134b2001K}
{Kwitter}, K.~B., \& {Henry}, R.~B.~C. 2022, \bibinfo{title}{{Planetary
  Nebulae: Sources of Enlightenment},} \pasp, 134, 022001,
  \dodoi{10.1088/1538-3873/ac32b1}

% type= article
\bibitem[{J.~H. {Lee} \& M.~G. {Lee}(2014){Lee} \& {Lee}}]{2014ApJ...793..134L}
{Lee}, J.~H., \& {Lee}, M.~G. 2014, \bibinfo{title}{{Properties of Optically
  Selected Supernova Remnant Candidates in M33},} \apj, 793, 134,
  \dodoi{10.1088/0004-637X/793/2/134}

% type= article
\bibitem[{Z. {Liu} {et~al.}(2021){Liu}, {Lin}, {Cao}, {Hu}, {Wei}, {Zhang},
  {Lin}, \& {Guo}}]{2021arXiv210314030L}
{Liu}, Z., {Lin}, Y., {Cao}, Y., {et~al.} 2021, \bibinfo{title}{{Swin
  Transformer: Hierarchical Vision Transformer using Shifted Windows},} arXiv
  e-prints, arXiv:2103.14030, \dodoi{10.48550/arXiv.2103.14030}

% type= article
\bibitem[{K.~S. {Long} {et~al.}(2018){Long}, {Blair}, {Milisavljevic},
  {Raymond}, \& {Winkler}}]{2018ApJ...855..140L}
{Long}, K.~S., {Blair}, W.~P., {Milisavljevic}, D., {Raymond}, J.~C., \&
  {Winkler}, P.~F. 2018, \bibinfo{title}{{MMT Spectroscopy of Supernova Remnant
  Candidates in M33},} \apj, 855, 140, \dodoi{10.3847/1538-4357/aaac7e}

% type= article
\bibitem[{K.~S. {Long} {et~al.}(2010){Long}, {Blair}, {Winkler}, {Becker},
  {Gaetz}, {Ghavamian}, {Helfand}, {Hughes}, {Kirshner}, {Kuntz}, \&
  et~al.}]{2010ApJS..187..495L}
{Long}, K.~S., {Blair}, W.~P., {Winkler}, P.~F., {et~al.} 2010,
  \bibinfo{title}{{The Chandra ACIS Survey of M33: X-ray, Optical, and Radio
  Properties of the Supernova Remnants},} \apjs, 187, 495,
  \dodoi{10.1088/0067-0049/187/2/495}

% type= article
\bibitem[{E.~A. {Magnier} \& J.-C. {Cuillandre}(2004){Magnier} \&
  {Cuillandre}}]{2004PASP..116..449M}
{Magnier}, E.~A., \& {Cuillandre}, J.-C. 2004, \bibinfo{title}{{The Elixir
  System: Data Characterization and Calibration at the Canada-France-Hawaii
  Telescope},} \pasp, 116, 449, \dodoi{10.1086/420756}

% type= article
\bibitem[{L. {Magrini} {et~al.}(2001){Magrini}, {Cardwell}, {Corradi},
  {Mampaso}, \& {Perinotto}}]{2001A&A...367..498M}
{Magrini}, L., {Cardwell}, A., {Corradi}, R.~L.~M., {Mampaso}, A., \&
  {Perinotto}, M. 2001, \bibinfo{title}{{Accurate positions of candidate
  planetary nebulae in M 33},} \aap, 367, 498,
  \dodoi{10.1051/0004-6361:20010044}

% type= article
\bibitem[{L. {Magrini} {et~al.}(2000){Magrini}, {Corradi}, {Mampaso}, \&
  {Perinotto}}]{2000A&A...355..713M}
{Magrini}, L., {Corradi}, R.~L.~M., {Mampaso}, A., \& {Perinotto}, M. 2000,
  \bibinfo{title}{{A search for planetary nebulae in M33},} \aap, 355, 713

% type= article
\bibitem[{L. {Magrini} {et~al.}(2009){Magrini}, {Stanghellini}, \&
  {Villaver}}]{2009ApJ...696..729M}
{Magrini}, L., {Stanghellini}, L., \& {Villaver}, E. 2009, \bibinfo{title}{{The
  Planetary Nebula Population of M33 and its Metallicity Gradient: A Look Into
  the Galaxy's Distant Past},} \apj, 696, 729,
  \dodoi{10.1088/0004-637X/696/1/729}

% type= article
\bibitem[{P. {Massey} {et~al.}(2006){Massey}, {Olsen}, {Hodge}, {Strong},
  {Jacoby}, {Schlingman}, \& {Smith}}]{2006AJ....131.2478M}
{Massey}, P., {Olsen}, K.~A.~G., {Hodge}, P.~W., {et~al.} 2006,
  \bibinfo{title}{{A Survey of Local Group Galaxies Currently Forming Stars. I.
  UBVRI Photometry of Stars in M31 and M33},} \aj, 131, 2478,
  \dodoi{10.1086/503256}

% type= article
\bibitem[{D.~S. {Mathewson} \& J.~N. {Clarke}(1973){Mathewson} \&
  {Clarke}}]{1973ApJ...180..725M}
{Mathewson}, D.~S., \& {Clarke}, J.~N. 1973, \bibinfo{title}{{Supernova
  remnants in the Large Magellanic Cloud.},} \apj, 180, 725,
  \dodoi{10.1086/152002}

% type= article
\bibitem[{F. {Ochsenbein} {et~al.}(2000){Ochsenbein}, {Bauer}, \&
  {Marcout}}]{2000A&AS..143...23O}
{Ochsenbein}, F., {Bauer}, P., \& {Marcout}, J. 2000, \bibinfo{title}{{The
  VizieR database of astronomical catalogues},} \aaps, 143, 23,
  \dodoi{10.1051/aas:2000169}

% type= article
\bibitem[{S. {Ren} {et~al.}(2015){Ren}, {He}, {Girshick}, \&
  {Sun}}]{2015arXiv150601497R}
{Ren}, S., {He}, K., {Girshick}, R., \& {Sun}, J. 2015, \bibinfo{title}{{Faster
  R-CNN: Towards Real-Time Object Detection with Region Proposal Networks},}
  arXiv e-prints, arXiv:1506.01497, \dodoi{10.48550/arXiv.1506.01497}

% type= inproceedings
\bibitem[{C. {Rodrigo} \& E. {Solano}(2020){Rodrigo} \&
  {Solano}}]{2020sea..confE.182R}
{Rodrigo}, C., \& {Solano}, E. 2020, \bibinfo{title}{{The SVO Filter Profile
  Service},} in XIV.0 Scientific Meeting (virtual) of the Spanish Astronomical
  Society, 182

% type= misc
\bibitem[{C. {Rodrigo} {et~al.}(2012){Rodrigo}, {Solano}, \&
  {Bayo}}]{2012ivoa.rept.1015R}
{Rodrigo}, C., {Solano}, E., \& {Bayo}, A. 2012, {SVO Filter Profile Service
  Version 1.0, IVOA Working Draft 15 October 2012},
  \dodoi{10.5479/ADS/bib/2012ivoa.rept.1015R}

% type= article
\bibitem[{C. {Rodrigo} {et~al.}(2024){Rodrigo}, {Cruz}, {Aguilar}, {Aller},
  {Solano}, {G{\'a}lvez-Ortiz}, {Jim{\'e}nez-Esteban}, {Mas-Buitrago}, {Bayo},
  {Cort{\'e}s-Contreras}, \& et~al.}]{2024A&A...689A..93R}
{Rodrigo}, C., {Cruz}, P., {Aguilar}, J.~F., {et~al.} 2024,
  \bibinfo{title}{{Photometric segregation of dwarf and giant FGK stars using
  the SVO Filter Profile Service and photometric tools},} \aap, 689, A93,
  \dodoi{10.1051/0004-6361/202449998}

% type= article
\bibitem[{T. {S{\'e}randour} {et~al.}(2026){S{\'e}randour}, {M{\'e}alier},
  {Colicchio}, {Daniel}, {Gilberton}, {Oros}, {Boch}, {Abdeslam}, \&
  {AIP-PN}}]{2026AJ....172..238S}
{S{\'e}randour}, T., {M{\'e}alier}, A.-L., {Colicchio}, B., {et~al.} 2026,
  \bibinfo{title}{{Identifying Planetary Nebulae Candidates from IPHAS and
  VPHAS+ Surveys via YOLO Deep Learning Models},} \aj, 172, 238,
  \dodoi{10.3847/1538-3881/aea417}

% type= article
\bibitem[{R. {Sun} {et~al.}(2024){Sun}, {Li}, {Parker}, {Li}, {Li}, {Cao}, \&
  {Jia}}]{2024MNRAS.528.4733S}
{Sun}, R., {Li}, Y., {Parker}, Q., {et~al.} 2024, \bibinfo{title}{{Artificial
  Intelligence Techniques for Uncovering Resolved Planetary Nebula Candidates
  from Wide-field VPHAS+ Survey Data},} \mnras, 528, 4733,
  \dodoi{10.1093/mnras/stad3954}

% type= article
\bibitem[{R. {T{\"u}llmann} {et~al.}(2011){T{\"u}llmann}
  {et~al.}}]{2011ApJS..193...31T}
{T{\"u}llmann}, R., {et~al.} 2011, \bibinfo{title}{{The Chandra ACIS Survey of
  M33 (ChASeM33): The Final Source Catalog},} \apjs, 193, 31,
  \dodoi{10.1088/0067-0049/193/2/31}

% type= article
\bibitem[{M.~J. {Veyette} {et~al.}(2014){Veyette}, {Williams}, {Dalcanton},
  {Balick}, {Caldwell}, {Fouesneau}, {Girardi}, {Gordon}, {Kalirai},
  {Rosenfield}, \& et~al.}]{2014ApJ...792..121V}
{Veyette}, M.~J., {Williams}, B.~F., {Dalcanton}, J.~J., {et~al.} 2014,
  \bibinfo{title}{{Panchromatic Hubble Andromeda Treasury. IX. A Photometric
  Survey of Planetary Nebulae in M31},} \apj, 792, 121,
  \dodoi{10.1088/0004-637X/792/2/121}

% type= article
\bibitem[{R.~L. {White} {et~al.}(2019){White} {et~al.}}]{2019ApJS..241...37W}
{White}, R.~L., {et~al.} 2019, \bibinfo{title}{{A New, Deep JVLA Radio Survey
  of M33},} \apjs, 241, 37, \dodoi{10.3847/1538-4365/ab0e89}

% type= article
\bibitem[{B.~F. {Williams} {et~al.}(2014){Williams}, {Lang}, {Dalcanton},
  {Dolphin}, {Weisz}, {Bell}, {Bianchi}, {Byler}, {Gilbert}, {Girardi}, \&
  et~al.}]{2014ApJS..215....9W}
{Williams}, B.~F., {Lang}, D., {Dalcanton}, J.~J., {et~al.} 2014,
  \bibinfo{title}{{The Panchromatic Hubble Andromeda Treasury. X. Ultraviolet
  to Infrared Photometry of 117 Million Equidistant Stars},} \apjs, 215, 9,
  \dodoi{10.1088/0067-0049/215/1/9}

% type= article
\bibitem[{B.~F. {Williams} {et~al.}(2021){Williams}, {Durbin}, {Dalcanton},
  {Lang}, {Girardi}, {Smercina}, {Dolphin}, {Weisz}, {Choi}, {Bell}, \&
  et~al.}]{2021ApJS..253...53W}
{Williams}, B.~F., {Durbin}, M.~J., {Dalcanton}, J.~J., {et~al.} 2021,
  \bibinfo{title}{{The Panchromatic Hubble Andromeda Treasury: Triangulum
  Extended Region (PHATTER). I. Ultraviolet to Infrared Photometry of 22
  Million Stars in M33},} \apjs, 253, 53, \dodoi{10.3847/1538-4365/abdf4e}

\end{thebibliography}

\end{document}